\pdfoutput=1
\documentclass[journal]{IEEEtran}

\usepackage{amsmath,amsfonts}
\usepackage{cite}
\usepackage{array}
\usepackage[caption=false,font=footnotesize,labelfont=rm,textfont=rm]{subfig}
\usepackage{booktabs}
\usepackage{enumitem}
\usepackage{stfloats}
\usepackage{url}
\usepackage{graphicx}
\usepackage{multirow}
\usepackage{xcolor}
\usepackage{tikz}
\usetikzlibrary{shapes.geometric,calc}
\usepackage{amssymb}

\title{Zero-Aware Sign Propagation for Precision-\\Scalable Booth Inner-Product Units}
\author{Mohd Yusuf Khan, Muhammad Yasir Khan, Mohd Faheem Khan, and Mohd Tasleem Khan,~\IEEEmembership{Senior Member,~IEEE}\thanks{Mohd Yusuf Khan and Muhammad Yasir Khan contributed equally.}\thanks{This work has been submitted to the IEEE for possible publication. Copyright may be transferred without notice, after which this version may no longer be accessible.}}

\begin{document}
\maketitle

\begin{abstract}
Precision-scalable inner-product units for neural networks become smaller when the signs of the partial products are propagated through the adder tree instead of negating each product in its lane. This brief shows that this area saving has a power cost: in placed and routed 45-nm units with 4 to 32 lanes, sign propagation reduces the area by 4\% to 7\% but increases the power by 16\% to 27\%, mainly because of glitches. We propose a zero-aware tree node that uses one-bit zero flags to avoid the subtraction of zero operands, prove that it is exact, and derive the number of subtractions that it avoids as a function of sparsity. For ResNet-8 operands, it avoids most of the subtractions and reduces the power of the sign-propagating unit by about one quarter, so that the unit is smaller than the conventional unit and also consumes 7\% to 17\% less power. This gain grows with sparsity and reaches about one third when 90\% of the activations are zero. The same zero detection in the conventional unit gives the lowest power for ResNet-8 at slightly more area. An independent implementation from the literature, extended by the same zero detection, confirms this ranking.
\end{abstract}


\section{Introduction}
\label{sec:intro}

\IEEEPARstart{I}{nner} products dominate the computation of neural-network (NN) inference~\cite{sze2017efficient}, and reducing their energy is a common goal of VLSI architectures for embedded inference~\cite{alhartomi2023low,khan2022}. Mixed-precision quantization assigns each layer the smallest adequate weight bit-width, which calls for units that support several bit-widths at run time~\cite{sharma2018bitfusion,judd2016stripes,zou2025bcim}.

A precision-scalable unit can be built from parallel lanes, each of which multiplies an activation by a 2-bit segment of a weight using Booth recoding, followed by an adder tree with shifts. In a conventional unit, each lane negates its own product when the Booth digit is negative. Golikov \emph{et al.}~\cite{golikov2025fased} instead propagate the signs through the tree and merge the negations with the additions, which removes the adder needed for negation in each lane. They report the area and the clock frequency of this unit, but not its power.

The power of this unit cannot be inferred from its area. Sign propagation turns many tree additions into subtractions, and their long carry chains cause glitches, which are extra signal transitions that occur because the inputs of a gate arrive at different times. In addition, many operands of quantized NNs are zero~\cite{albericio2016cnvlutin}, but the tree still subtracts them, which causes switching without any effect on the result.

Existing methods do not address this problem. Skipping zero activations~\cite{albericio2016cnvlutin} requires lanes that proceed independently and thus changes the dataflow. Gating the negation of zero Booth digits~\cite{garrett2006booth} applies to multipliers that negate their own products. In a sign-propagating unit, however, the negation takes place in the tree and depends on the signs of two operands. A zero operand must therefore be handled without losing the sign of the other operand.

This brief quantifies the power cost of sign propagation and removes it with zero-aware tree nodes. Its contributions are:
\begin{enumerate}[leftmargin=*,nosep]
\item We present, to the best of our knowledge, the first post-route analysis of the power cost of sign propagation in Booth units and identify glitches as its main cause.
\item We propose a zero-aware tree node, prove that it is exact, and derive a closed-form expression for the subtractions that remain. For ResNet-8, it makes the sign-propagating unit better than the conventional unit in area and power.
\item We extend the known gating of zero Booth digits in the conventional unit to zero activations and show for which sparsity and design goal each unit is preferable.
\end{enumerate}
The remainder of this brief is organized as follows. Section~\ref{sec:units} describes the existing units and presents and analyzes the proposed ones. Section~\ref{sec:method} explains the method, Section~\ref{sec:results} discusses the results, and Section~\ref{sec:conclusion} concludes the brief.

\section{Proposed Zero-Aware Units}
\label{sec:units}

\subsection{Background}
\label{sec:base}

An $n$-lane precision-scalable unit accumulates the inner product of 8-bit signed activations and $B$-bit signed weights, with $B\in\{2,4,8\}$; this brief evaluates the 4-bit and 8-bit modes, which preserve model accuracy. Each weight is split into 2-bit segments, one per lane, so a cycle processes $2n/B$ weights. Lane $i$ receives a segment $c_i$ and an activation $a_i$, and the $B/2$ lanes of one weight share the same activation. For example, an 8-bit weight occupies four lanes, so a 16-lane unit processes four 8-bit or eight 4-bit weights per cycle.

Each lane recodes its segment into a radix-4 Booth digit $d_i\in\{0,\pm1,\pm2\}$ from the group $g_i=(c_i[1],c_i[0],p_i)$, where the pad bit $p_i$ is the most significant bit of the next lower segment of the same weight, or 0 for the lowest segment. The lane product is $d_ia_i=(-1)^{s_i}m_i$, with the 10-bit partial product $m_i=|d_i|\,a_i$ and the sign $s_i=c_i[1]$. A binary tree adds the lane products, and an accumulator adds the tree output. To align the segments of one weight, the left input of each first-level node is shifted by 2 bits if $B\geq4$, and that of each second-level node by 4 bits if $B=8$.

The conventional Booth unit (CBU) computes $(-1)^{s_i}m_i$ in every lane by inverting $m_i$ and adding 1 when $s_i=1$. The sign-propagating unit (SPU)~\cite{golikov2025fased} omits this step and passes $m_i$ and $s_i$ to the tree. Each tree node receives a left input $(L,s_L)$, with $L$ already shifted, and a right input $(R,s_R)$, which represent the values $(-1)^{s_L}L$ and $(-1)^{s_R}R$. Its output $(S,s)$ represents their sum $(-1)^{s}S$ with
\begin{equation}
t=s_L\oplus s_R,\qquad s=s_L,\qquad S=L+(R\oplus t)+t,
\label{eq:spu}
\end{equation}
where $R\oplus t$ inverts every bit of $R$ when $t=1$; the node thus subtracts $R$ when the signs differ. The accumulator adds or subtracts the tree output according to $s$. The CBU and the SPU correspond to base-bvw and FASED-VW in~\cite{golikov2025fased}.

\begin{figure}[t]
\centering
\tikzset{
  >=latex, line width=0.6pt, font=\normalsize,
  blk/.style={draw, align=center, inner sep=2pt, minimum height=6.5mm},
  add/.style={blk, fill=black!12},
  za/.style={blk, minimum width=9mm},
  sh/.style={draw, trapezium, trapezium angle=70, minimum width=8mm, minimum height=4.5mm, inner sep=0.5pt, shape border rotate=180},
  lbl/.style={font=\small, inner sep=1pt},
}
\begin{minipage}[c]{0.50\columnwidth}
\subfloat[]{\resizebox{\linewidth}{!}{%
\begin{tikzpicture}
  \foreach \i/\x in {3/0, 2/1.3, 1/2.6, 0/3.9} {
    \node (in\i) at (\x,2.8) {$c_\i,a_\i$};
    \node[blk, minimum width=10mm] (ln\i) at (\x,2.0) {Lane\,$\i$};
    \draw[->] (in\i) -- (ln\i);
  }
  \node[sh] (sh3) at (0,1.05) {$\ll2$};
  \node[sh] (sh1) at (2.6,1.05) {$\ll2$};
  \draw[->] (ln3) -- (sh3);  \draw[->] (ln1) -- (sh1);
  \node[za] (n1) at (0.65,0.15) {ZA};
  \node[za] (n0) at (3.25,0.15) {ZA};
  \draw[->] (sh3) |- (n1.west);  \draw[->] (ln2) |- (n1.east);
  \draw[->] (sh1) |- (n0.west);  \draw[->] (ln0) |- (n0.east);
  \node[sh] (sh4) at (0.65,-0.75) {$\ll4$};
  \draw[->] (n1) -- (sh4);
  \node[za] (n2) at (1.95,-1.5) {ZA};
  \draw[->] (sh4) |- (n2.west);  \draw[->] (n0) |- (n2.east);
  \node[za] (rt) at (1.95,-2.4) {ZA};
  \node[blk, minimum width=9mm] (acc) at (1.95,-3.25) {ACC};
  \draw[->] (n2) -- (rt);  \draw[->] (rt) -- (acc);
  \draw[->] (acc.east) -- ++(0.45,0) |- (rt.east);
  \draw[->] (acc.south) -- ++(0,-0.4) node[below] {$y$};
  \node[lbl, anchor=west] at (3.95,1.25) {$m_i,s_i,z_i$};
  \node[lbl, anchor=west] at (3.3,-0.55) {$S,s,z$};
  \node[lbl, align=left, anchor=west] at (2.98,-3.15) {$\ll2$: $B\geq4$\\$\ll4$: $B=8$};
\end{tikzpicture}}\label{fig:unit}}
\end{minipage}\hfill
\begin{minipage}[c]{0.47\columnwidth}
\subfloat[]{\resizebox{\linewidth}{!}{%
\begin{tikzpicture}
  \node (ci) at (0.3,2.65) {$c_i,\,p_i$};
  \node (ai) at (2.75,2.65) {$a_i$};
  \node[blk, minimum width=16mm] (rec) at (0.3,1.85) {Booth\\[-2pt]recoder};
  \draw[->] (ci) -- (rec);
  \node[blk, minimum width=12mm] (sel) at (2.75,0.75) {$0,a_i,$\\[-2pt]$2a_i$};
  \draw[->] (ai) -- (sel);
  \draw[->] (rec.east) -- node[lbl, above] {$|d_i|$} (1.95,1.85) |- (sel.west);
  \node[add, minimum width=14mm] (zd) at (0.3,0.75) {$g_i\in$\\[-2pt]$\{000,111\}$};
  \draw[->] (rec) -- (zd);
  \node[add, minimum width=10mm] (z0) at (3.95,1.85) {$a_i=0$};
  \draw[->] (ai) ++(0,-0.35) -| (z0);
  \node[add, circle, inner sep=1pt, minimum height=0pt] (or) at (1.5,-0.25) {$\vee$};
  \draw[->] (zd) |- (or);  \draw[->] (z0) |- (or);
  \node (s) at (-0.75,-0.95) {$s_i$};
  \node (z) at (1.5,-0.95) {$z_i$};
  \node (m) at (2.75,-0.95) {$m_i$};
  \draw[->] (rec.west) -| (s);  \draw[->] (or) -- (z);  \draw[->] (sel) -- (m);
\end{tikzpicture}}\label{fig:lane}}\\[1mm]
\subfloat[]{\resizebox{\linewidth}{!}{%
\begin{tikzpicture}
  \node (L) at (0,2.35) {$L$};
  \node (R) at (0,1.65) {$R$};
  \node[draw, circle, inner sep=0.6pt] (x) at (2.3,1.65) {$\oplus$};
  \node[blk, minimum width=8mm, minimum height=14mm] (ad) at (3.6,2.0) {$+$};
  \draw[->] (L) -- (L -| ad.west);
  \draw[->] (R) -- (x);  \draw[->] (x) -- (x -| ad.west);
  \node[blk, inner sep=1.5pt] (xs) at (0.85,0.85) {XOR};
  \node[lbl, anchor=east] (a1) at (0.15,0.98) {$s_L$};  \draw[->] (a1) -- (a1 -| xs.west);
  \node[lbl, anchor=east] (a2) at (0.15,0.72) {$s_R$};  \draw[->] (a2) -- (a2 -| xs.west);
  \node[add, inner sep=1.5pt] (nor) at (0.85,0.1) {NOR};
  \node[lbl, anchor=east] (b1) at (0.15,0.23) {$z_L$};  \draw[->] (b1) -- (b1 -| nor.west);
  \node[lbl, anchor=east] (b2) at (0.15,-0.03) {$z_R$};  \draw[->] (b2) -- (b2 -| nor.west);
  \node[add, inner sep=1.5pt] (kill) at (2.3,0.5) {AND};
  \draw[->] (xs.east) -- ++(0.35,0) |- ($(kill.west)+(0,0.1)$);
  \draw[->] (nor.east) -- ++(0.5,0) |- ($(kill.west)+(0,-0.1)$);
  \draw[->] (kill.north) -- node[lbl, right] {$t$} (x.south);
  \draw[->] (kill.east) -| node[lbl, pos=0.75, right] {$c_{\mathrm{in}}$} (ad.south);
  \node[add, inner sep=1.5pt, minimum width=9mm] (smux) at (2.3,-0.7) {MUX};
  \node[lbl, anchor=east] (c1) at (1.55,-0.57) {$s_L$};  \draw[->] (c1) -- (c1 -| smux.west);
  \node[lbl, anchor=east] (c2) at (1.55,-0.83) {$s_R$};  \draw[->] (c2) -- (c2 -| smux.west);
  \node[lbl, anchor=north] (c3) at (2.3,-1.2) {$z_L$};  \draw[->] (c3) -- (smux.south);
  \node[add, inner sep=1.5pt, minimum width=9mm] (zand) at (2.3,-1.95) {AND};
  \node[lbl, anchor=east] (d1) at (1.55,-1.82) {$z_L$};  \draw[->] (d1) -- (d1 -| zand.west);
  \node[lbl, anchor=east] (d2) at (1.55,-2.08) {$z_R$};  \draw[->] (d2) -- (d2 -| zand.west);
  \node (S) at (4.55,2.0) {$S$};  \draw[->] (ad.east) -- (S);
  \node (so) at (4.55,-0.7) {$s$};  \draw[->] (smux.east) -- (so);
  \node (zo) at (4.55,-1.95) {$z$};  \draw[->] (zand.east) -- (zo);
\end{tikzpicture}}\label{fig:node}}
\end{minipage}
\caption{Zero-aware sign-propagating unit (SPU-Z). (a) Four-lane unit with zero-aware (ZA) add/subtract nodes and accumulator (ACC). (b) Lane $i$: Booth recoding, partial-product selection, and zero detection. (c) ZA node. Without the shaded blocks and with $s=s_L$, the unit is the SPU.}
\label{fig:spuz}
\end{figure}
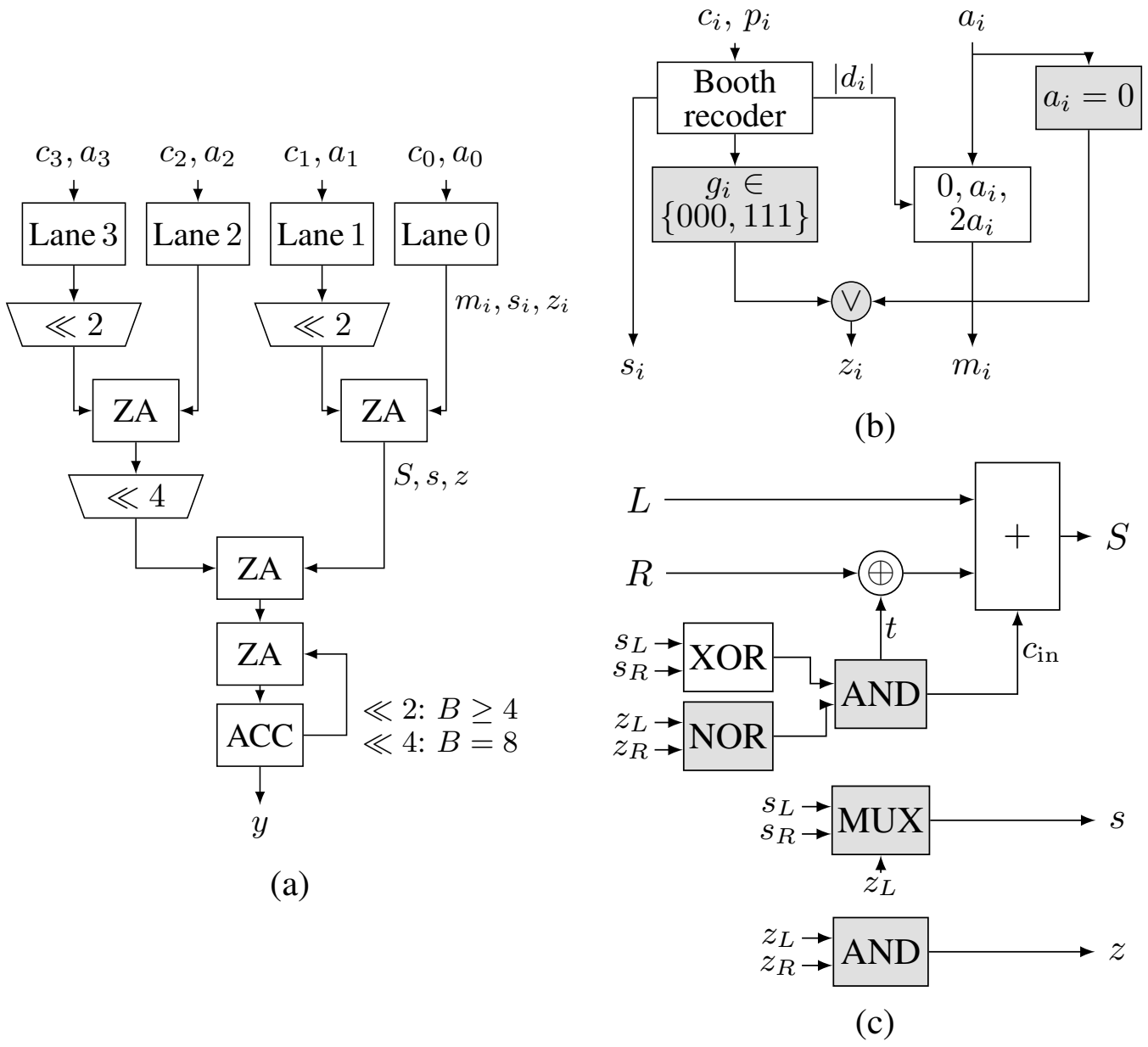

\subsection{Zero-Aware Sign Propagation}
\label{sec:zero}

A lane product is zero when its Booth digit or its activation is zero. Since the groups $000$ and $111$ encode a zero digit, lane $i$ sets a zero flag $z_i=1$ if $g_i\in\{000,111\}$ or $a_i=0$, and $z_i=0$ otherwise. Both the CBU and the SPU waste switching on such products. In the CBU, a zero product with $s_i=1$ is inverted into all ones, and adding 1 ripples a carry through the lane only to return zero. In the SPU, a node with $R=0$ and $t=1$ does the same over the wider node adder, and a node with $L=0$ and $t=1$ negates $R$ unnecessarily.

The proposed zero-aware (ZA) node avoids both cases. Since the sign is needed by the tree, a zero operand cannot simply be ignored; instead, each node receives the flags $z_L$ and $z_R$ of its inputs and passes up $z=z_L\wedge z_R$. As shown in Fig.~\ref{fig:spuz}(c), it computes
\begin{equation}
\begin{gathered}
t=(s_L\oplus s_R)\wedge\lnot z_L\wedge\lnot z_R,\qquad S=L+(R\oplus t)+t,\\
s=(z_L\wedge s_R)\vee(\lnot z_L\wedge s_L).
\end{gathered}
\label{eq:za}
\end{equation}
If $R$ is zero, the node adds instead of subtracting and returns $S=L$ without inversion (carry-kill). If $L$ is zero, it also adds, and it takes the sign of $R$ (sign steering), so $R$ passes without being negated. Otherwise, it operates as in~\eqref{eq:spu}. The accumulator uses $t=s\wedge\lnot z$. The resulting unit, called SPU-Z, is shown in Fig.~\ref{fig:spuz}(a). Each node needs one additional flag, a few gates, and a sign multiplexer, independent of its width.

The same flags can be used in the CBU. In the resulting zero-gated CBU (CBU-Z), a lane negates its product only if $s_i\wedge\lnot z_i=1$. This extends the known gating for zero digits~\cite{garrett2006booth} to zero activations.

\begin{figure}[t]
\centering
\definecolor{lyA}{HTML}{3D6FE0}\definecolor{lyB}{HTML}{E03C3C}\definecolor{lyC}{HTML}{35C04A}%
\definecolor{lyD}{HTML}{F2C12E}\definecolor{lyE}{HTML}{C04FE0}\definecolor{lyF}{HTML}{2FD0D8}%
\definecolor{lyG}{HTML}{FF8A2A}%
\newcommand{\lykey}[2]{\textcolor{#1}{\rule{1.3ex}{1.3ex}}\,#2}%
\subfloat[]{\includegraphics[width=0.42\columnwidth]{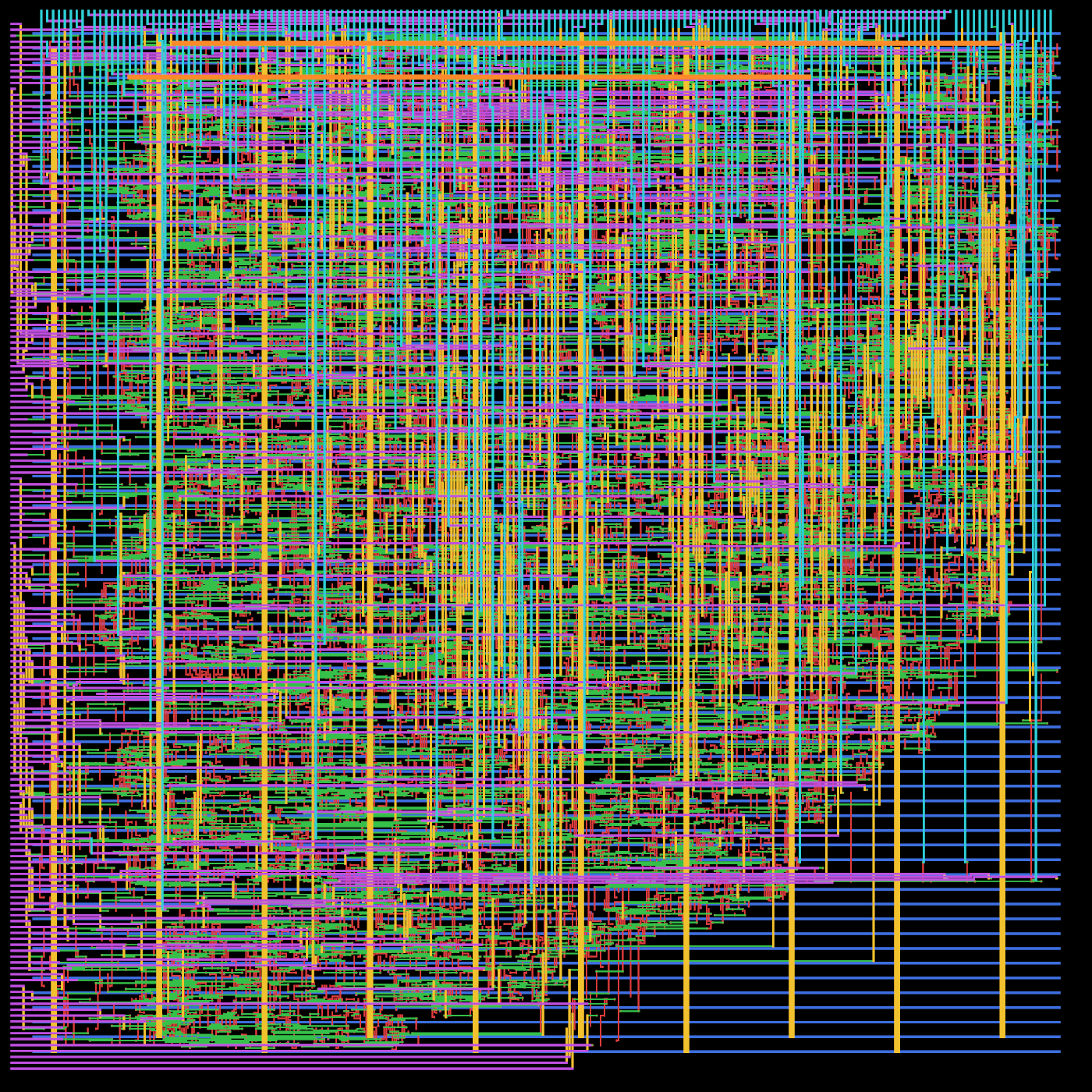}}\hspace{5mm}
\subfloat[]{\includegraphics[width=0.42\columnwidth]{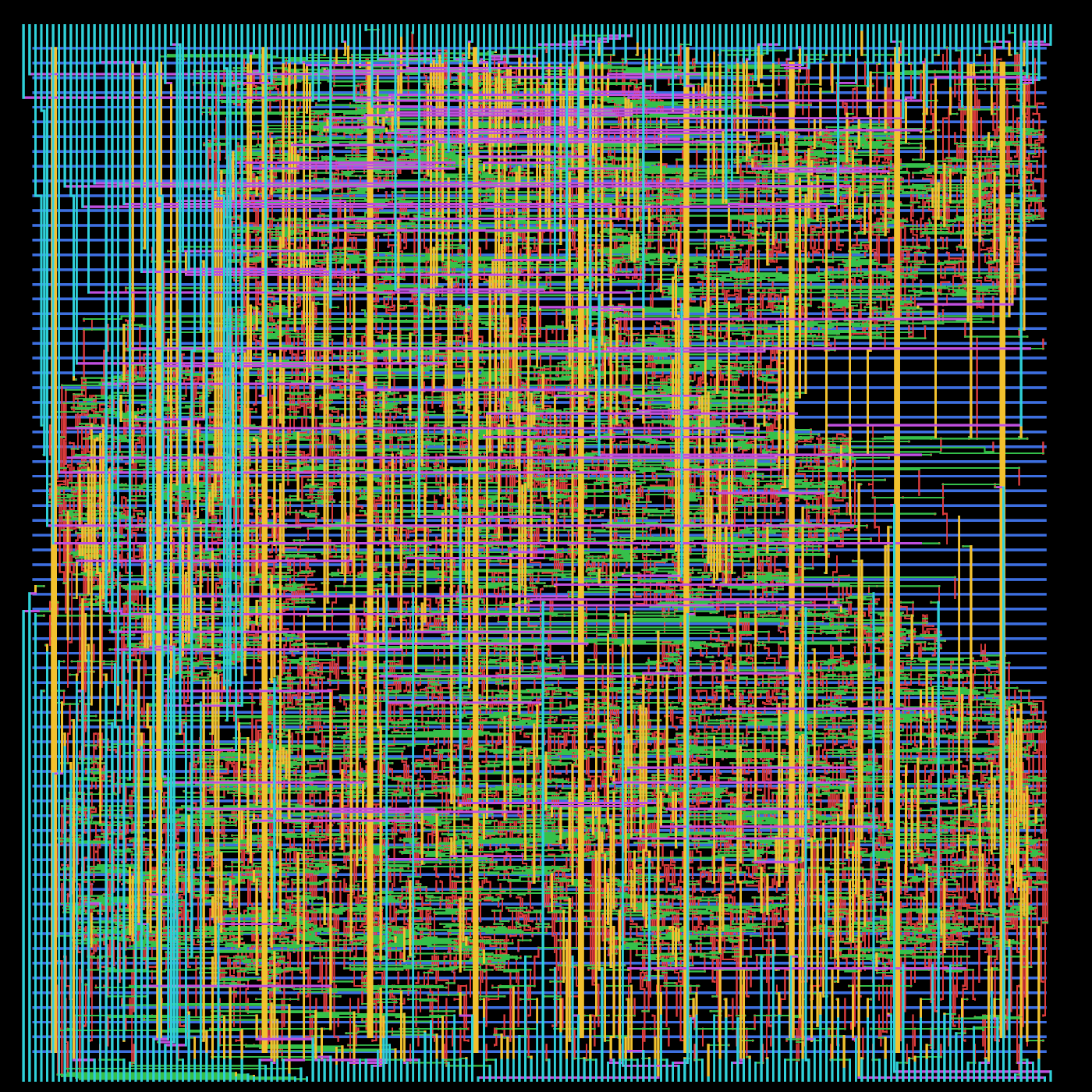}}\\[3pt]
{\footnotesize\lykey{lyA}{M1}\enspace\lykey{lyB}{M2}\enspace\lykey{lyC}{M3}\enspace\lykey{lyD}{M4}\enspace\lykey{lyE}{M5}\enspace\lykey{lyF}{M6}\enspace\lykey{lyG}{M7}}
\caption{Routed layouts of the 32-lane units at 65\% utilization, drawn at the same scale. (a) CBU-Z, $101.6\times101.6~\mu$m$^2$. (b) SPU-Z, $100.2\times100.2~\mu$m$^2$. Only the metal routing (M1 to M7) is shown.}
\label{fig:layout}
\end{figure}

\begin{figure*}[t]
\centering
\includegraphics[width=\textwidth]{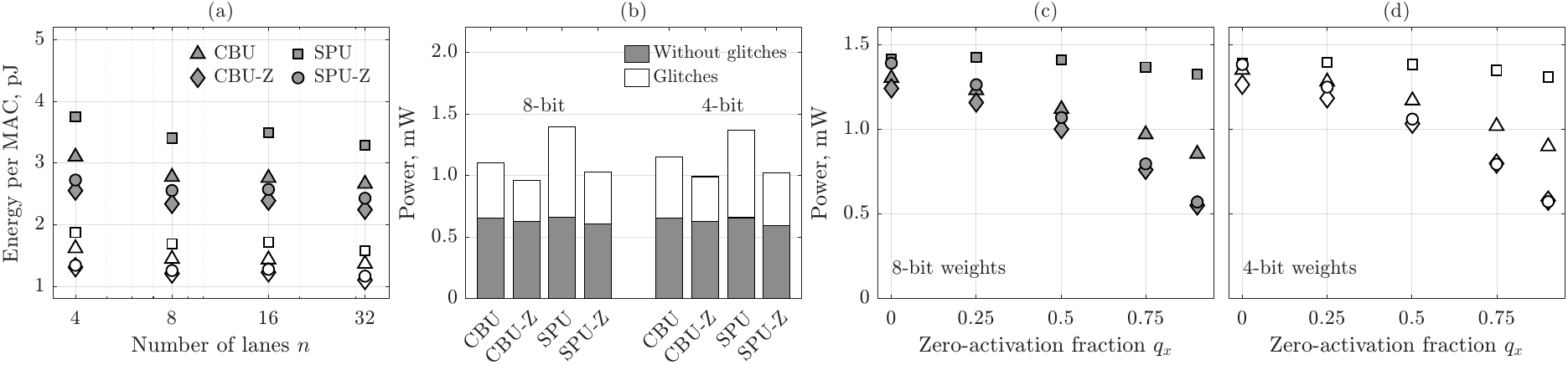}
\caption{Post-route power. (a) Energy per MAC operation for ResNet-8 (mean of three layouts). (b) Power with and without glitches for ResNet-8 at $n=16$. (c), (d) Power versus the fraction $q_x$ of zero activations at $n=16$. Grey markers: 8-bit weights; open markers: 4-bit weights. (b)--(d) use 65\% utilization.}
\label{fig:power}
\end{figure*}

\subsection{Analysis}
\label{sec:analysis}

\emph{Exactness:} In two's complement, $(R\oplus t)+t=(-1)^tR$, so the ZA node computes $S=L+(-1)^tR$. If $z_L=z_R=0$, then $(-1)^sS=(-1)^{s_L}L+(-1)^{s_R}R$ as in~\eqref{eq:spu}. If $z_L=0$ and $z_R=1$, then $R=0$ and $(-1)^sS=(-1)^{s_L}L$. If $z_L=1$, then $L=0$ and $(-1)^sS=(-1)^{s_R}R$. Each node thus returns the sum of its input values, and by induction the tree is exact.

\emph{Zero Booth digits:} If $g_i\in\{000,111\}$, then $s_i=c_i[1]=p_i$, and $p_i$ is the sign $s_{i-1}$ of the next lower lane of the same weight. Except in the lowest lane of a weight, a zero digit therefore has the same sign as the lane below it. By induction, a left operand that is zero because of its digits has $s_L=s_R$ in every node within a weight and never causes a subtraction, even in the SPU. Zero activations have no such relation and are the main source of unnecessary subtractions.

\emph{Number of subtractions:} Tree level $l$ has $n_l=n/2^l$ nodes. Let $\tau_l$ be the fraction of them with $t=1$ in the SPU. Since the signs depend only on the weights, the average number of subtractions per cycle, $N_{\mathrm{SPU}}=\sum_{l} n_l\tau_l$ with $1\leq l\leq\log_2 n$, does not depend on the activations. In the SPU-Z, a zero activation removes all subtractions of its weight in the first $b=\log_2(B/2)$ levels, because the lanes of a weight share it. For fractions $q_x$ and $q_d$ of zero activations and digits, independent operands, and equally likely signs above level $b$,
\begin{equation}
\begin{gathered}
N_{\mathrm{SPU\text{-}Z}}=(1-q_x)\sum_{l=1}^{b}n_l\tau'_l+\tfrac{1}{2}\!\sum_{l=b+1}^{\log_2 n}n_l\bigl(1-\zeta^{2^{l-b-1}}\bigr)^2,\\
\zeta=q_x+(1-q_x)\,q_d^{B/2},
\end{gathered}
\label{eq:nspuz}
\end{equation}
where $\tau'_l$ is the fraction of nodes with $t=1$ in the SPU-Z for nonzero activations and $\zeta$ is the probability that all lanes of a weight are zero. For the ResNet-8 operands of Section~\ref{sec:method}, about 60\% of the subtractions are avoided, and \eqref{eq:nspuz} predicts the counted fraction within three percentage points.

\section{Evaluation Method}
\label{sec:method}

The evaluation uses open-source tools and a gate-level simulator written for this work. All units are generated from one parameterized RTL description and have identical input registers, operand formats, and 26-bit accumulators, and each tree node has the smallest width that cannot overflow. The RTL is simulated with Verilator~\cite{verilator} and compared with a software reference for $n\in\{4,8,16,32\}$ and $B\in\{2,4,8\}$ with random, corner-case, and ResNet-8 operands.

The units are synthesized with Yosys~0.71~\cite{wolf_yosys} to the Nangate 45-nm Open Cell Library~\cite{nangate45} (typical corner, 1.1~V, 25~$^\circ$C) and placed and routed with OpenROAD~\cite{ajayi2019openroad}, including the power grid, the clock tree, and detailed routing. Synthesis targets area, the layout uses a clock constraint of 4~ns, and setup timing is not optimized. The library, tool settings, constraints, and operands are the same for all units. Each unit is laid out at core utilizations of 60\%, 65\%, and 70\%, and we report the mean of the three layouts. Their spread is below 4\% in area and power and below 7\% in the maximum clock frequency $f_{\max}$. The router reports no design-rule violations for any layout. Fig.~\ref{fig:layout} shows the layouts of the two 32-lane units with zero detection. At the same utilization, the SPU-Z needs the smaller die.

Timing and power are computed with OpenSTA~\cite{opensta} from the parasitics extracted from the layout. For power, we simulate each routed netlist with the cell delays of its layout, so that glitches are included. Our event-driven simulator uses inertial delays, so pulses shorter than a gate delay are suppressed, and passes the switching activity of every net to OpenSTA. In every cycle, the accumulator output equals the software reference. Unless stated otherwise, power values are for 100~MHz and include leakage and the clock tree.

The operands come from the MLPerf Tiny ResNet-8 model~\cite{banbury2021mlperftiny} for CIFAR-10 with symmetric quantization. The model with 8-bit weights is quantized after training and reaches 87.06\% top-1 accuracy, and that with 4-bit weights is fine-tuned with learned step sizes~\cite{esser2020lsq} and reaches 86.34\%, compared with 87.19\% in floating point. All units process the same 684 inner products with 98\,924 multiply-accumulate (MAC) operations. They are drawn at random from the nine convolution layers in proportion to their operation counts. About half of the activations and more than one third of the Booth digits are zero, so about 70\% of the lane products are zero. A second random sample changes the power by less than 0.5\% at $n=16$.

\begin{table}[t]
\centering
\caption{Post-Route Area, $f_{\max}$, and Power at 100~MHz}
\label{tab:main}
\scriptsize
\setlength{\tabcolsep}{2.6pt}
\begin{tabular}{@{}clrrcrrrr@{}}
\toprule
\multirow{2}{*}{$n$} & \multirow{2}{*}{Unit} & \multicolumn{2}{c}{Area} & $f_{\max}$ & \multicolumn{2}{c}{8-bit weights} & \multicolumn{2}{c}{4-bit weights} \\
\cmidrule(lr){3-4}\cmidrule(lr){6-7}\cmidrule(l){8-9}
 & & $\mu$m$^2$ & \% & MHz & mW & \% & mW & \% \\
\midrule
4 & CBU & 995 & -- & 446 & 0.310 & -- & 0.324 & -- \\
 & CBU-Z & 1003 & $+$0.9 & 443 & 0.256 & \textbf{$\boldsymbol{-}$17.7} & 0.262 & \textbf{$\boldsymbol{-}$19.0} \\
 & SPU & 954 & $-$4.0 & 481 & 0.375 & $+$20.9 & 0.375 & $+$15.8 \\
 & SPU-Z & 984 & \textbf{$\boldsymbol{-}$1.0} & 434 & 0.273 & \textbf{$\boldsymbol{-}$12.2} & 0.269 & \textbf{$\boldsymbol{-}$17.1} \\
\midrule
8 & CBU & 1750 & -- & 435 & 0.555 & -- & 0.579 & -- \\
 & CBU-Z & 1755 & $+$0.3 & 439 & 0.468 & \textbf{$\boldsymbol{-}$15.8} & 0.484 & \textbf{$\boldsymbol{-}$16.4} \\
 & SPU & 1650 & $-$5.7 & 447 & 0.681 & $+$22.7 & 0.677 & $+$17.0 \\
 & SPU-Z & 1718 & \textbf{$\boldsymbol{-}$1.8} & 418 & 0.511 & \textbf{$\boldsymbol{-}$7.9} & 0.503 & \textbf{$\boldsymbol{-}$13.1} \\
\midrule
16 & CBU & 3300 & -- & 391 & 1.104 & -- & 1.148 & -- \\
 & CBU-Z & 3302 & $+$0.1 & 380 & 0.956 & \textbf{$\boldsymbol{-}$13.4} & 0.983 & \textbf{$\boldsymbol{-}$14.4} \\
 & SPU & 3078 & $-$6.7 & 405 & 1.397 & $+$26.5 & 1.375 & $+$19.7 \\
 & SPU-Z & 3226 & \textbf{$\boldsymbol{-}$2.2} & 376 & 1.030 & \textbf{$\boldsymbol{-}$6.7} & 1.021 & \textbf{$\boldsymbol{-}$11.1} \\
\midrule
32 & CBU & 6310 & -- & 344 & 2.132 & -- & 2.189 & -- \\
 & CBU-Z & 6324 & $+$0.2 & 330 & 1.796 & \textbf{$\boldsymbol{-}$15.8} & 1.768 & \textbf{$\boldsymbol{-}$19.2} \\
 & SPU & 5850 & $-$7.3 & 347 & 2.632 & $+$23.5 & 2.530 & $+$15.6 \\
 & SPU-Z & 6166 & \textbf{$\boldsymbol{-}$2.3} & 350 & 1.944 & \textbf{$\boldsymbol{-}$8.8} & 1.867 & \textbf{$\boldsymbol{-}$14.7} \\
\bottomrule
\end{tabular}

\smallskip
\parbox{\columnwidth}{\scriptsize \%: change relative to the CBU with the same $n$. Bold: improvement over the CBU by the units with the proposed zero detection (CBU-Z, SPU-Z).}
\end{table}

\section{Results and Discussion}
\label{sec:results}

\subsection{Area and Power}
\label{sec:areapower}

Table~\ref{tab:main} lists the area, $f_{\max}$, and power, and Fig.~\ref{fig:power}(a) shows the corresponding energy per MAC. The SPU is smaller than the CBU for every $n$, and its area advantage grows with $n$, but it also consumes 16\% to 27\% more power. To find the reason, we repeat the simulation with zero delays, which removes all glitches, as shown in Fig.~\ref{fig:power}(b) for $n=16$. Without glitches, the SPU and the CBU consume nearly the same power, with a difference of at most about 5\% for all $n$. Glitches thus cause most of the additional power; at $n=16$, they account for about half of the total power of the SPU, a larger share than in the CBU. A likely reason is the place of the negation. In the CBU, the carry of a negation starts in a 10-bit lane. In the SPU, it runs through a wider node and disturbs all later nodes.

The proposed ZA node removes this power cost. The SPU-Z consumes about one quarter less power than the SPU for at most 6\% more area. As a result, it is better than the CBU for every $n$ and both bit-widths, with less area and 7\% to 17\% less power. Most of the saving comes from carry-kill. Sign steering adds less than two percentage points at $n=16$ with 8-bit weights mainly because, as shown in Section~\ref{sec:analysis}, left operands with zero digits cause no subtraction.

The same zero detection also reduces the power of the CBU at almost the same area, so the CBU-Z has the lowest power for ResNet-8. The SPU-Z is about 2\% smaller than the CBU-Z but consumes up to 9\% more power, because the negations of nonzero products remain in its tree. This ranking is visible only when glitches are included; without them, the SPU-Z would appear to consume less power.

The $f_{\max}$ values of the four units differ by at most 11\% at each $n$. At 250~MHz instead of 100~MHz, the power differences relative to the CBU change by at most 1.4 percentage points for $n=16$ and $32$.

\begin{table}[t]
\centering
\caption{Change Relative to the CBU at $n=32$ (\%)}
\label{tab:auth}
\scriptsize
\setlength{\tabcolsep}{4pt}
\begin{tabular}{@{}lcccccc@{}}
\toprule
\multirow{2}{*}{Unit} & \multicolumn{3}{c}{Our RTL} & \multicolumn{3}{c}{RTL of~\cite{golikov2025fased}} \\
\cmidrule(lr){2-4}\cmidrule(l){5-7}
 & Area & 8-bit & 4-bit & Area & 8-bit & 4-bit \\
\midrule
SPU~\cite{golikov2025fased} & $-$7.3 & $+$23.5 & $+$15.6 & $-$5.0 & $+$16.8 & $+$18.4 \\
CBU-Z & $+$0.2 & \textbf{$\boldsymbol{-}$15.8} & \textbf{$\boldsymbol{-}$19.2} & $+$1.9 & \textbf{$\boldsymbol{-}$17.7} & \textbf{$\boldsymbol{-}$18.3} \\
SPU-Z & \textbf{$\boldsymbol{-}$2.3} & \textbf{$\boldsymbol{-}$8.8} & \textbf{$\boldsymbol{-}$14.7} & \textbf{$\boldsymbol{-}$0.4} & \textbf{$\boldsymbol{-}$11.3} & \textbf{$\boldsymbol{-}$15.3} \\
\bottomrule
\end{tabular}

\smallskip
\parbox{\columnwidth}{\scriptsize 8-bit, 4-bit: power with 8-bit and 4-bit weights. Bold: improvement over the CBU by the proposed zero detection.}
\end{table}

\subsection{Effect of Sparsity, Validation, and Design Choice}
\label{sec:sparsity}

Figs.~\ref{fig:power}(c) and (d) show the power when each activation is replaced by zero with probability $q_x$ and otherwise by a random nonzero activation of ResNet-8. The power of the SPU hardly changes with $q_x$, since $N_{\mathrm{SPU}}$ does not depend on the activations. That of the SPU-Z falls by more than half. This agrees with~\eqref{eq:nspuz}, according to which the fraction of avoided subtractions rises from 13\% at $q_x=0$ to 93\% at $q_x=0.9$ with 8-bit weights; the counted values differ by less than one percentage point. At $q_x=0.9$, the SPU-Z consumes less than half the power of the SPU and about one third less than the CBU. Its gap to the CBU-Z also closes: with 4-bit weights and $q_x\geq0.75$, the SPU-Z is smaller than both conventional units and has the lowest power, although by a narrow margin. Without zero activations, only zero digits can be exploited, and the SPU-Z consumes up to 7\% more power than the CBU. By interpolation, it becomes better than the CBU at $q_x\approx0.35$ and $0.13$ with 8-bit and 4-bit weights, below the value of ResNet-8.

To check that the results do not depend on our RTL, we repeat the evaluation with the 32-lane CBU and SPU of~\cite{golikov2025fased}, whose RTL is available in~\cite{fased_rtl}. We add only our registers, accumulator width, and zero detection. As Table~\ref{tab:auth} shows, the ranking in area and power is the same, and the SPU-Z again improves on the CBU in both. With this RTL, however, the SPU-Z is slower than the CBU-Z (313 versus 368~MHz). In both implementations, the area advantage of the SPU is smaller than the factor of 1.41 reported in~\cite{golikov2025fased}, likely due to the cell library, the tool versions, and the registers, which make up one quarter of the area at $n=32$.

In summary, the SPU-Z suits area-limited designs and workloads with high sparsity, provided that its clock frequency is sufficient. The CBU-Z suits power-limited designs with moderate sparsity. The study covers one 45-nm library, one network, and trees of carry-propagate adders without pipelining, as in~\cite{golikov2025fased}. Carry-save adders or pipelining, which shorten the glitching paths, can be combined with the ZA node.

\section{Conclusion}
\label{sec:conclusion}

Sign propagation reduces the area of a precision-scalable Booth inner-product unit, but post-route analysis shows that it increases the power by 16\% to 27\%, mainly because of glitches. The proposed zero-aware tree node removes this cost by avoiding the subtraction of zero operands. For ResNet-8, the resulting unit is smaller than the conventional unit and consumes 7\% to 17\% less power, and the saving grows to about one third at high sparsity. If power is more important than area, the same zero detection in the conventional unit gives the lowest power for slightly more area.

\bibliographystyle{IEEEtran}
\bibliography{ref}

\begin{thebibliography}{10}
\providecommand{\url}[1]{#1}
\csname url@samestyle\endcsname
\providecommand{\newblock}{\relax}
\providecommand{\bibinfo}[2]{#2}
\providecommand{\BIBentrySTDinterwordspacing}{\spaceskip=0pt\relax}
\providecommand{\BIBentryALTinterwordstretchfactor}{4}
\providecommand{\BIBentryALTinterwordspacing}{\spaceskip=\fontdimen2\font plus
\BIBentryALTinterwordstretchfactor\fontdimen3\font minus
  \fontdimen4\font\relax}
\providecommand{\BIBforeignlanguage}[2]{{%
\expandafter\ifx\csname l@#1\endcsname\relax
\typeout{** WARNING: IEEEtran.bst: No hyphenation pattern has been}%
\typeout{** loaded for the language `#1'. Using the pattern for}%
\typeout{** the default language instead.}%
\else
\language=\csname l@#1\endcsname
\fi
#2}}
\providecommand{\BIBdecl}{\relax}
\BIBdecl

\bibitem{sze2017efficient}
V.~Sze, Y.-H. Chen, T.-J. Yang, and J.~S. Emer, ``Efficient processing of deep
  neural networks: A tutorial and survey,'' \emph{Proc. IEEE}, vol. 105,
  no.~12, pp. 2295--2329, 2017.

\bibitem{alhartomi2023low}
M.~A. Alhartomi \emph{et~al.}, ``Low-area and low-power {VLSI} architectures
  for long short-term memory networks,'' \emph{IEEE J. Emerg. Sel. Topics
  Circuits Syst.}, vol.~13, no.~4, pp. 1000--1014, 2023.

\bibitem{khan2022}
M.~T. Khan, H.~E. Yantır, K.~N. Salama, and A.~M. Eltawil, ``Architectural
  trade-off analysis for accelerating {LSTM} network using radix-r {OBC}
  scheme,'' \emph{IEEE Trans. Circuits Syst. I, Reg. Papers}, vol.~70, no.~1,
  pp. 266--279, 2023.

\bibitem{sharma2018bitfusion}
H.~Sharma \emph{et~al.}, ``Bit fusion: Bit-level dynamically composable
  architecture for accelerating deep neural networks,'' in \emph{Proc. ACM/IEEE
  Int. Symp. Comput. Archit. (ISCA)}, 2018, pp. 764--775.

\bibitem{judd2016stripes}
P.~Judd, J.~Albericio, T.~Hetherington, T.~M. Aamodt, and A.~Moshovos,
  ``Stripes: Bit-serial deep neural network computing,'' in \emph{Proc.
  IEEE/ACM Int. Symp. Microarchit. (MICRO)}, 2016, pp. 1--12.

\bibitem{zou2025bcim}
D.~Zou, G.~Zhang, X.~Zhang, M.~Wang, and Z.~Wang, ``An efficient and
  precision-reconfigurable digital {CIM} macro for {DNN} accelerators,''
  \emph{IEEE Trans. Very Large Scale Integr. (VLSI) Syst.}, vol.~33, no.~2, pp.
  563--567, 2025.

\bibitem{golikov2025fased}
P.~Golikov, K.~Ganesan, G.~Pekhimenko, and M.~C. Jeffrey, ``Fusing adds and
  shifts for efficient dot products,'' \emph{IEEE Comput. Archit. Lett.},
  vol.~25, no.~1, pp. 33--36, 2026.

\bibitem{albericio2016cnvlutin}
J.~Albericio, P.~Judd, T.~Hetherington, T.~Aamodt, N.~E. Jerger, and
  A.~Moshovos, ``Cnvlutin: Ineffectual-neuron-free deep neural network
  computing,'' in \emph{Proc. ACM/IEEE Int. Symp. Comput. Archit. (ISCA)},
  2016, pp. 1--13.

\bibitem{garrett2006booth}
D.~Garrett, G.~Knagge, and C.~J. Nicol, ``Power efficient {Booth} recoded
  multiplier and method of multiplication,'' U.S. Patent 7\,069\,290, 2006.

\bibitem{verilator}
W.~Snyder \emph{et~al.}, ``Verilator,'' \url{https://verilator.org}.

\bibitem{wolf_yosys}
C.~Wolf, ``Yosys open {SYnthesis} suite,'' \url{https://yosyshq.net/yosys/}.

\bibitem{nangate45}
{Nangate, Inc.}, ``{NanGate} {FreePDK45} open cell library,''
  \url{https://github.com/The-OpenROAD-Project/OpenROAD-flow-scripts}, 2008.

\bibitem{ajayi2019openroad}
T.~Ajayi \emph{et~al.}, ``Toward an open-source digital flow: First learnings
  from the {OpenROAD} project,'' in \emph{Proc. ACM/IEEE Design Autom. Conf.
  (DAC)}, 2019, pp. 1--4.

\bibitem{opensta}
{Parallax Software, Inc.}, ``{OpenSTA}: Parallax static timing analyzer,''
  \url{https://github.com/parallaxsw/OpenSTA}, version 3.2.0.

\bibitem{banbury2021mlperftiny}
C.~Banbury \emph{et~al.}, ``{MLPerf} {Tiny} benchmark,'' in \emph{Proc. NeurIPS
  Datasets Benchmarks Track}, 2021.

\bibitem{esser2020lsq}
S.~K. Esser, J.~L. McKinstry, D.~Bablani, R.~Appuswamy, and D.~S. Modha,
  ``Learned step size quantization,'' in \emph{Proc. Int. Conf. Learn.
  Represent. (ICLR)}, 2020.

\bibitem{fased_rtl}
P.~Golikov \emph{et~al.}, ``fased-verilog,''
  \url{https://github.com/mcj-group/fased-verilog}, 2026, commit 9002336.

\end{thebibliography}

\end{document}